\documentclass[5p,times,twocolumn]{elsarticle}
\usepackage{amsmath,amssymb,mathtools,bm,graphicx,booktabs,microtype}
\usepackage[hidelinks]{hyperref}
\usepackage{etoolbox}
\usepackage{xcolor,needspace}
\newif\ifshowrevisions
\showrevisionstrue

\biboptions{sort&compress}
\makeatletter
\patchcmd{\MaketitleBox}{\elsaddress\par\vskip36pt}{\elsaddress\par\vskip12pt}{}{\PackageWarning{PLB}{Affiliation spacing patch did not match}}

\newcommand{\ii}{\mathrm i}
\newcommand{\sn}{\operatorname{sn}}
\newcommand{\cn}{\operatorname{cn}}
\newcommand{\dn}{\operatorname{dn}}
\newcommand{\PB}{\mathrm{PB}}
\begin{document}
\begin{frontmatter}
\title{Out-of-time-order correlators, classical-quantum correspondence, \\and the pulsating string worldsheet}
\author[bits]{Aritra Banerjee}
\ead{aritra.banerjee@pilani.bits-pilani.ac.in}
\address[bits]{Department of Physics, Birla Institute of Technology and Science - Pilani, Rajasthan, 333031, India}
\begin{abstract}
In this work, we study Out-of-time-order correlators (OTOCs) of physical normal fluctuations on a circular pulsating string in $\mathbb R\times S^2$. Using the Lam\'e form of the fluctuation equation, we obtain exact finite-time OTOCs in the quadratic theory. We then derive the normal-field Hamiltonian through quartic order and evaluate the leading inverse-tension correction for a pure Gaussian initial state implementing Weyl ordering and a spatial Fourier cutoff. At this order the standard Wigner-Weyl correspondence relates the quantum OTOC to the average squared classical response of an ensemble of initially deformed strings. The leading response variance involves only the zero and twice-winding harmonics, whereas the shift of its mean samples the entire retained spectrum and is ultraviolet sensitive. We examine the dependence on the preparation and estimate the range of perturbative validity of our results.
\end{abstract}
\end{frontmatter}

\section{Introduction}
Out-of-time-order correlators (OTOCs) have been used to study the sensitivity of quantum dynamics to perturbations, and in suitable systems to diagnose chaos and scrambling
\cite{LarkinOvchinnikov1969,MaldacenaShenkerStanford2016,MichelUrbinaSchlagheck2024}.
A large OTOC, however, need not be a signature of chaos. This is already apparent in simple quantum mechanical systems with unstable classical trajectories
\cite{Ali:2019zcj,Hashimoto:2017oit,Qu:2021ius,Hashimoto2020,Xu2020,ChakrabortyMaity2024,Morita:2021syq,Banerjee:2026fjz}.
For an extended object such as a string, there is a further question: how does the geometry of the background determine the response, and how do interactions between its fluctuations change it?

OTOCs of string fluctuations have been studied for holographic open strings
\cite{deBoer2018,Giombi2023,GiombiKomatsu2024,KawamotoLeeYeh2025}
and for closed strings in confining geometries
\cite{ShuklaRiyazMahapatra2025}. The distinction between instability and chaos is important in interpreting such calculations \cite{DjukicCubrovic2024}.
Here we choose an integrable classical model: the bosonic string in $\mathbb R\times S^2$, whose sphere sector is the classical $O(3)$ sigma model \cite{Pohlmeyer1976rev}. The configuration also has a classical embedding in the integrable $AdS_5\times S^5$ superstring \cite{BenaPolchinskiRoiban2004rev}. Integrability of the target space does not exclude unstable particular solutions or large finite-time responses, instead it implies that such a response alone is not evidence of chaotic dynamics. We therefore ask what the OTOC measures mode by mode, first for linear fluctuations and then when their interactions make the response depend on the initial configuration.

The circular pulsating string \cite{Minahan2002,DimovRashkov2004,Smedback2004} is especially useful since the normal fluctuation equation is of Lam\'e type, as established in the studies of its one-loop energies and covariant perturbations \cite{BeccariaShort2010,Beccaria2010,Barik2018}. A target-space isometry necessarily generates a linearised solution. We use this solution to identify which canonical response a particular OTOC selects and to separate a change of orientation from an actual change of shape. We then compare the finite-time response with the stability information in the formal monodromy of the elliptic equation. The pulsating worldsheet degenerates at collapse, so we compute the OTOCs on a smooth portion of the motion where the normal fluctuations are well defined.

We take $T$ to be the string tension, set $\hbar=1$, and expand in inverse powers of $T$. In the unit-radius $AdS_5\times S^5$ embedding one would identify $T=\sqrt{\lambda}/(2\pi)$ with $\lambda$ the 't Hooft coupling \cite{Beccaria2010}. We restrict to the bosonic sigma model on the sphere\footnote{Although the classical embedding is consistent, the other transverse bosons and fermions of the full superstring need not decouple from this field in quantum perturbation theory. Their contributions can occur at the same order $1/T$.} and quantise only the single normal field of the reduced bosonic Nambu--Goto model, with a finite spatial Fourier cutoff and a specified Weyl ordering. This defines a regulated toy model with a hierarchy of interactions. 

At quadratic order the OTOC is the square of a state-independent response. At the first interacting order it becomes sensitive to the initial fluctuations. The general truncated Wigner approximation \cite{Polkovnikov2010} allows us to describe the leading correction in terms of classical evolution of an ensemble of initially perturbed strings. For our chosen observable, the leading variance of the response receives contributions from only two harmonics, whereas the shift of its mean involves all retained modes. We evaluate these terms at fixed cutoff, study their preparation dependence and estimate the range of validity.

\section{The string and its physical fluctuations}
\begin{figure}[!t]
 \centering\includegraphics[width=.98\columnwidth]{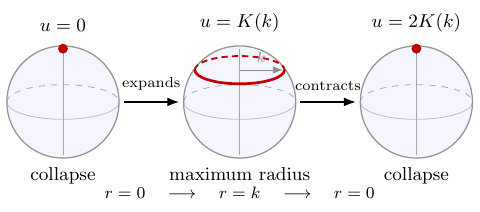}
 \caption{One expansion and contraction of the circular string (red) on a unit sphere. At either endpoint the loop shrinks to a point, but the ambient sphere does not collapse. The drawing shows the circle once, irrespective of its winding.}
 \label{collapse}
\end{figure}

Consider a closed string with $0\leq\sigma<2\pi$ in the geometry
\begin{equation}
 ds^2=-dt^2+d\theta^2+\sin^2\theta\,d\phi^2.
\end{equation}
In conformal gauge the Polyakov action is $S=(T/2)\int d\tau d\sigma\,G_{MN}(\dot X^M\dot X^N-X^{\prime M}X^{\prime N})$. The circular solution \cite{Beccaria2010,Barik2018} has
\begin{equation}
 t=\kappa\tau,\quad \theta=\theta_{\rm cl}(\tau),\quad \phi=m\sigma,
\end{equation}
where the positive integer $m$ is the azimuthal winding number and $\tau$ is worldsheet time. The polar equation and the Virasoro constraint are
\begin{align}
 \ddot\theta_{\rm cl}+m^2\sin\theta_{\rm cl}\cos\theta_{\rm cl}&=0,~~
 \dot\theta_{\rm cl}^{\,2}+m^2\sin^2\theta_{\rm cl}=\kappa^2.
\end{align}
Put $k=\kappa/m\in(0,1)$ and $u=m\tau$. On one expansion and contraction interval the solution reads
\begin{equation}
 s=k\sn(u,k),\quad c=\dn(u,k),\quad v=mk\cn(u,k),
 \label{bg}
\end{equation}
where $s=\sin\theta_{\rm cl}$, $c=\cos\theta_{\rm cl}$, $v=\dot\theta_{\rm cl}$, and $k$ is the elliptic modulus. The radius of the circular string is $r=s$ on this interval. It grows from zero to $k$ at $u=K(k)$, then returns to zero at $u=2K(k)$, where $K$ is the complete elliptic integral of the first kind. The physical length is $2\pi m r$. Thus at collapse all points of the string coincide at the north pole, although the sphere itself is unchanged (Fig.~\ref{collapse}). The induced metric is $\gamma_{ab}=m^2s^2\operatorname{diag}(-1,1)$, which degenerates at collapse. We therefore work on a compact interval $I$ strictly inside $(0,2K/m)$, where the normal frame is well defined.

A variation of the polar angle alone is not the physical transverse field, since part of it is tangential and can be removed by a change of worldsheet coordinates. Instead, the tangent vectors $(\kappa,v,0)$ and $(0,0,m)$ give the unit spacelike normal
\begin{equation}
 N^M=\frac{1}{ms}(v,\kappa,0),\qquad N^2=1.
\end{equation}
The normal displacement is denoted by $\chi$. With $K_{ab}=N_M\nabla_a\partial_b X^M$, the two nonzero components of the extrinsic curvature are $K_{\tau\tau}=K_{\sigma\sigma}=-\kappa mc$. The covariant normal equation of a minimal worldsheet \cite{GarrigaVilenkin1991,Barik2018} is
\begin{equation}
 \Box_\gamma\chi+[K_{ab}K^{ab}+\operatorname{Ric}(N,N)]\chi=0.
\end{equation}
Here $K_{ab}K^{ab}=2\kappa^2c^2/(m^2s^4)$ and $\operatorname{Ric}(N,N)=\kappa^2/(m^2s^2)$. Since $\Box_\gamma=(-\partial_\tau^2+\partial_\sigma^2)/(m^2s^2)$, the normal equation becomes
\begin{align}
 \ddot\chi-\partial_\sigma^2\chi-M^2(\tau)\chi&=0,~~
 M^2(\tau)=\kappa^2(2/s^2-1).
 \label{mass}
\end{align}
This equation was obtained in \cite{BeccariaShort2010,Barik2018}; its inverted term grows as the radius decreases. With $\chi=\sum_n\chi_n e^{in\sigma}$ it reduces to
\begin{equation}
 \frac{d^2\chi_n}{du^2}+\left[\frac{n^2}{m^2}+k^2-\frac{2}{\sn^2(u,k)}\right]\chi_n=0.
 \label{mode}
\end{equation}
This is the type-II Lam\'e operator of \cite{Beccaria2010}. In what follows, we use its exact solutions to construct the response between two times.

\section{Exact quadratic OTOCs and rotations}
\subsection{Elliptic equation and observable}
For half-periods $K(k)$ and $\ii K(\sqrt{1-k^2})$, an identity \cite{DLMF23Relations} gives
\begin{equation}
 \wp(u)=\sn^{-2}(u,k)-(1+k^2)/3.
\end{equation}
In terms of $\wp$, \eqref{mode} takes the form $\chi_n''=[2\wp(u)+\mathcal B_n]\chi_n$, with $\mathcal B_n=(2-k^2)/3-n^2/m^2$. For $a_n$ satisfying $\wp(a_n)=\mathcal B_n$ and $\wp'(a_n)\ne0$, the two independent solutions $y_{1,2}$ are Hermite--Weierstrass functions \cite{DLMF29,DLMF23}. We will only need their Wronskian and their values and derivatives at the two times.
At the exceptional half-periods the first solution $y_1$ is respectively $\cn/\sn$, $\dn/\sn$ or $1/\sn$, for $n=0$, $n^2=m^2(1-k^2)$ or $n^2=m^2$. A second solution is $y_1\int^u dv/y_1(v)^2$ on intervals where $y_1\ne0$, extended by ordinary initial-value uniqueness at its interior zeros.

To relate these solutions to an OTOC, we rescale the normal field, $\varphi=\sqrt T\chi$. Its quadratic Lagrangian density is
\begin{equation}
\mathcal L_2=(\dot\varphi^2-\varphi'^2+M^2\varphi^2)/2,
\end{equation}
with $\pi=\dot\varphi$ at this order. For an orthonormal real Fourier function $f_n$ define $Q_n=\int f_n\varphi\,d\sigma$ and $P_n=\int f_n\pi\,d\sigma$. We use $f_{n,c}=\cos(n\sigma)/\sqrt\pi$, $f_{n,s}=\sin(n\sigma)/\sqrt\pi$ for $n>0$, and $f_0=1/\sqrt{2\pi}$. Each real mode canonically obeys $[Q_n,P_n]=\ii$ at equal times. Let the two solutions $A_n(u,u_0)$ and $B_n(u,u_0)$ have initial data $(1,0)$ and $(0,1)$ for the value and its $\tau$-derivative, respectively. In terms of any basis $y_1,y_2$ of \eqref{mode}, they read
\begin{align}
 A_n&=\frac{y_1(u)y_2'(u_0)-y_2(u)y_1'(u_0)}{W_u},\\
 B_n&=\frac{y_1(u_0)y_2(u)-y_2(u_0)y_1(u)}{mW_u},
 \label{prop}
\end{align}
where $W_u=y_1y_2'-y_1'y_2$, primes denoting derivatives with respect to $u$, is the Wronskian and the factor of $m$ converts the rescaled time derivative to the canonical velocity. The Fourier solution is then $Q_n(\tau)=A_n Q_n(\tau_0)+B_nP_n(\tau_0)$, and the transfer matrix with rows $(A_n,B_n)$ and $(\dot A_n,\dot B_n)$ has determinant one. Since the free commutators are numbers, in any normalised state
\begin{align}
 C_{QP}^{(n)}&=-\langle[Q_n(\tau),P_n(\tau_0)]^2\rangle=A_n^2,\\
 C_{QQ}^{(n)}&=-\langle[Q_n(\tau),Q_n(\tau_0)]^2\rangle=B_n^2.
 \label{freeC}
\end{align}
We use OTOC for the combination $-\langle[W,V]^2\rangle=-\langle WVWV\rangle+\langle WVVW\rangle+\langle VWWV\rangle-\langle VWVW\rangle$, not just the alternating word $\langle WVWV\rangle$. Classically, $A_n=\partial Q_n(\tau)/\partial Q_n(\tau_0)$ and $B_n=\partial Q_n(\tau)/\partial P_n(\tau_0)$, so that the two OTOCs measure the responses to an initial displacement and an initial momentum. Unless specified otherwise, we choose the cosine harmonic, $W=Q_{m,c}(\tau)$ and $V=P_{m,c}(\tau_0)$, to measure the response to an initial displacement of this mode.
\subsection{The winding-matched mode and geometrical amplification}
\begin{figure}[t]
 \centering\includegraphics[width=.94\columnwidth]{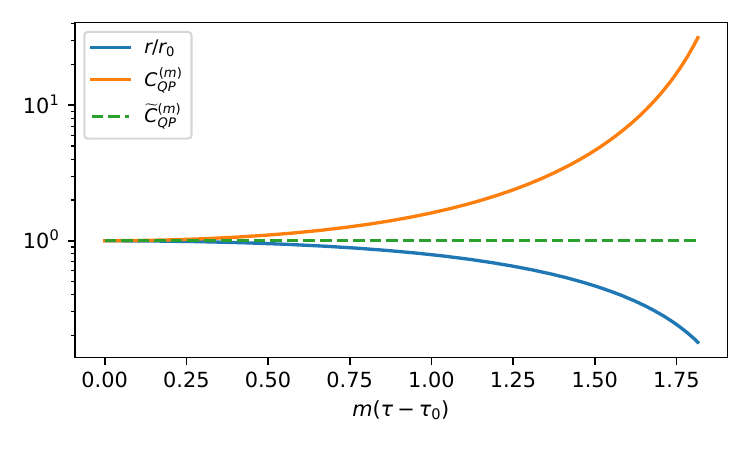}
 \caption{The radius $r/r(\tau_0)$, the exact free $QP$ OTOC and the geometrically rescaled response \eqref{rescaledresponse}, for $k=0.8$ and $w=m(\tau-\tau_0)$. The response increases as the circle shrinks; the rescaled rotational response stays constant. The plot stops before the pole at $w=K$.}
 \label{response}
\end{figure}

Let us start with $n=m$, for which the simple solution is $y_1=1/\sn(u,k)$. Let $F(u,u_0)=\int_{u_0}^u\sn^2(v,k)\,dv=[u-u_0-E(u,k)+E(u_0,k)]/k^2$, where $E(u,k)=\int_0^u\dn^2(v,k)\,dv$. Reduction of order yields $y_2=F/\sn u$ and $W_u=1$. Hence, suppressing the elliptic modulus,
\begin{align}
 A_m&=\frac{\sn u_0}{\sn u}+\frac{\cn u_0\dn u_0}{\sn^2u_0\sn u}F,
~~ B_m=\frac{F}{m\sn u_0\sn u}.
\end{align}
At the maximal radius $u_0=K$, $\sn K=1$ and $\cn K=0$, giving the exact results
\begin{align}
 C_{QP}^{(m)}(\tau,K/m)&=\sn^{-2}(m\tau,k),\label{exact}\\
 C_{QQ}^{(m)}(\tau,K/m)&=\frac{F(u,K)^2}{m^2\sn^2(u,k)}.
\end{align}
Since $r(\tau)=k\sn(m\tau,k)$ and $r(\tau_0)=k$, the first of these results can be written as
\begin{equation}
 C_{QP}^{(m)}(\tau,K/m)=\frac{r^2(\tau_0)}{r^2(\tau)}.
 \label{radiusresponse}
\end{equation}
The amplification therefore follows the shrinking radius. At the next collapse, $\tau_c=2K/m$, we have $\sn(m\tau,k)=m(\tau_c-\tau)+O((\tau_c-\tau)^3)$. Consequently, at the collapse,
\begin{equation}
 C_{QP}^{(m)}\sim\frac{1}{m^2(\tau_c-\tau)^2}.
\end{equation}
This is an algebraic divergence in the time remaining before collapse, not an asymptotic exponential regime. The general time expression is periodic, with poles at the collapse points. Figure~\ref{response} shows how the response follows the changing radius.

Consider an infinitesimal rotation about the sphere's $Y$ axis. In angular coordinates its displacement is $\delta\theta=\epsilon\cos\phi$, $\delta\phi=-\epsilon\cot\theta\sin\phi$. Its normal projection on the circular solution is
\begin{equation}
 N\cdot\delta X=\epsilon\frac{\cos(m\sigma)}{\sn(u,k)}.
 \label{rot}
\end{equation}
At $u_0=K$ this solution has vanishing initial velocity, and it is precisely the solution that gives \eqref{exact}. A finite rotation changes the orientation but not the shape or energy of the circle. The divergence of its normal projection as $u\to2K$ reflects the degenerating normal frame, while the rotated embedding itself stays regular. In particular, the exact response is not a growth of the rotation angle. The rotation is a physical target-space symmetry, not a worldsheet gauge variation. The second $n=m$ solution is not a constant rotation\footnote{This is obtained by reduction of order as $y_2(u)=y_1(u)\int_{u_0}^{u}dv/y_1^2(v)=[u-u_0-E(u,k)+E(u_0,k)]/[k^2\sn(u,k)]$.}. A time translation supplies the $n=0$ solution $N\cdot\delta X=-\epsilon\cn u/\sn u$, so that not every nonrotational mode changes the shape either.

This distinction can be made more transparent by comparing the perturbations at the same target-space time. In the normal gauge the linear displacement has $\delta t=v\chi/(ms)$ and $\delta\theta=\kappa\chi/(ms)$.\footnote{The perturbed and unperturbed strings
at the same worldsheet time $\tau$ are now at
different target-space times $t$. To compare them at
equal target time, we must evaluate the unperturbed
string at $\tau+\delta t/\kappa$.} The change of polar angle at fixed target time is
\begin{align}
 \widetilde\chi&=\delta\theta-\frac{v}{\kappa}\delta t
 =\frac{\kappa^2-v^2}{\kappa ms}\chi
 =\frac{s}{k}\chi.
 \label{fixedtargettime}
\end{align}
Here we used the Virasoro constraint. For the rotation \eqref{rot} this is just $\epsilon\cos(m\sigma)$. In terms of the rescaled mode $\widetilde Q_m=(s/k)Q_m$, with the original initial momentum insertion unchanged, we have
\begin{equation}
 \widetilde C_{QP}^{(m)}=\frac{s^2(\tau)}{k^2}C_{QP}^{(m)}=1
 \label{rescaledresponse}
\end{equation}
at the instant at which the pulsating string reaches its largest size. Consequently, at this particular choice of initial time, the OTOC measures the normal projection of a pure rigid rotation. This is a different observable, not a change in the dynamics. It displays explicitly how the normal projection amplifies the response of a fixed rotation.\footnote{The rescaled polar displacement may look like the Pohlmeyer field. For linearised fluctuations preserving the target-space energy, the linearised Pohlmeyer angle actually satisfies $\delta\psi=-2\dot{\widetilde\chi}/(ms)$ \cite{Pohlmeyer1976rev,KatsinisMitsoulasPastras2018rev}. Our rescaled normal field measures a displacement of the string, whereas the Pohlmeyer field measures a change in the relative angle between its two worldsheet light-cone tangent vectors. A rigid rotation therefore leaves the Pohlmeyer field unchanged.}

For the modes with $n\ne m$, the squared frequency at maximal radius is $\omega_n^2=n^2-m^2(2-k^2)$, so that the unscaled $C_{QP}^{(n)}=1-\omega_n^2(\tau-\tau_0)^2+O((\tau-\tau_0)^3)$. The modes with $|n|<m\sqrt{2-k^2}$ are initially inverted, and among the nonzero modes those with $0<|n|<m$ are more strongly inverted than the rotational harmonic. For $m=3$, $k=0.8$ ($\omega_n^2 = n^2-12.24$), the $n=4,5$ modes have $\omega_n^2=3.76,12.76$, respectively, and initially decrease rather than increase. The $n=1,2$ modes are more strongly inverted than $n=3$. Unlike the rotational solution, they change the string configuration, not simply its orientation. For a multiply wound string these are perturbations of the embedding as a function of $\sigma$: different passes around the same circle can move differently. The exceptional elliptic solutions themselves belong to the known Lam\'e problem \cite{Beccaria2010,Barik2018} and their symmetry interpretation here follows directly by projecting the corresponding isometries.

\subsection{Formal monodromy and finite-time response}
The coefficient in \eqref{mode} has period $2K$ in $u$, though it has poles at $u=2jK$, $j\in\mathbb Z$. It is useful to compare the short-time OTOCs with the known Floquet analysis of the Lam\'e operator \cite{Beccaria2010}. Using $K'=K(\sqrt{1-k^2})$ and $\sn^{-2}(u,k)=k^2\sn^2(u+\ii K',k)$, we can write the equation as the standard single-gap problem
\begin{equation}
 \left[-\frac{d^2}{dx^2}+2k^2\sn^2(x,k)\right]y=\Lambda_n y,
 \qquad \Lambda_n=k^2+\frac{n^2}{m^2},
 \label{floquetlame}
\end{equation}
where $x=u+\ii K'$. On a real nonsingular contour the band edges of this operator are $k^2$, $1$ and $1+k^2$, with the Jacobi functions $\dn x$, $\cn x$ and $\sn x$ as the corresponding solutions. The two allowed bands are $[k^2,1]$ and $[1+k^2,\infty)$ \cite{Beccaria2010}. Thus the formal allowed intervals in $n$ are
\begin{equation}
 0\leq |n|\leq m\sqrt{1-k^2},\qquad |n|\geq m,
 \label{bands}
\end{equation}
with the gap between them. The same stability bands describe the analytically continued normal equation. Although the normal fluctuations can diverge at collapse, their local solutions contain poles but no logarithmic branch points, so that continuation around a collapse point is unambiguous.\footnote{With $h=u-2jK$, the potential is $2/h^2$ plus an even regular series. The indicial equation is $r(r-1)-2=0$, with roots $-1,2$. For the smaller root the resonance at order three is unobstructed, i.e. the odd coefficients of the potential vanish and the order-one coefficient of the Frobenius series is zero. Both local solutions are meromorphic, so the contour can be displaced from the poles without changing the multipliers.}

Let $\mathcal M_n$ be the transfer matrix over $2K$ for the regular equation \eqref{floquetlame}. Its determinant is one and its discriminant is $\mathcal D_n=\operatorname{tr}\mathcal M_n$. At nondegenerate points in an allowed band $|\mathcal D_n|<2$ and its powers are bounded. In the gap $|\mathcal D_n|>2$ there is an exponentially growing Floquet solution. The formal exponent in worldsheet time in the gap is
\begin{equation}
 \lambda_{F,n}=\frac{m}{2K}\operatorname{arcosh}\frac{|\mathcal D_n|}{2}.
\end{equation}
At a band edge the multipliers are $\pm1$, and secular growth is possible. In our example $m=3$, $k=0.8$, the first band ends at $|n|=1.8$. Both $n=1$ and $n=2$ are initially inverted, but the former lies in an allowed band and the latter in the formal gap, with $\lambda_{F,2}\simeq0.45114$ in worldsheet time. The rotational harmonic $n=3$ lies at a band edge. Thus, an initially increasing OTOC need not imply an accumulating instability over repeated pulsations.

For the winding-matched harmonic we can find the formal transfer matrix explicitly. The first solution $1/\sn u$ changes sign under $u\to u+2K$. The integral in the second solution changes by
\begin{equation}
 I_k=\int_K^{3K}\sn^2(u,k)\,du=\frac{2[K-E(K,k)]}{k^2}.
\end{equation}
Using the initial data at $u_0=K$, the transfer matrix in the canonical variables $(Q_m,P_m)$ after one coefficient period is
\begin{equation}
 \mathcal M_m^{\rm mer}=-\begin{pmatrix}1&I_k/m\\0&1\end{pmatrix}.
\end{equation}
Its $N$th power is $(-1)^N\left(\begin{smallmatrix}1&NI_k/m\\0&1\end{smallmatrix}\right)$. Under this formal continuation, the stroboscopic OTOCs would be $C_{QP}^{(m)}=1$ and $C_{QQ}^{(m)}=(NI_k/m)^2$, without exponential Floquet growth. Two coefficient periods correspond to a full period of the signed classical pulsation. The rotational response is thus a band-edge solution and the independent solution exhibits secular rather than exponential growth in this continuation.

Since the normal frame degenerates at collapse, its physical interpretation over successive pulsations requires a separate analysis of the string perturbations in regular embedding coordinates. Moreover, even a physical Floquet instability would not imply chaos in this integrable system. In what follows, we restrict ourselves to a single smooth pulsation interval and investigate how interactions modify the normal-field response.

\section{Interactions of the normal field}
To determine how the response depends on the initial deformation, we now derive the interactions of the same normal field. For a normal displacement, we use the embedding
\begin{align}
 t_\chi&=\kappa\tau+\frac{v\chi}{ms},&
 \theta_\chi&=\theta_{\rm cl}+\frac{\kappa\chi}{ms},&
 \phi_\chi&=m\sigma.
 \label{embed}
\end{align}
Since meridians are great circles, \eqref{embed} is the geodesic displacement $\exp_X(\chi N)$, the natural covariant completion of the linear normal field. The vertices below refer to this choice. The $(t_\chi,\theta_\chi)$ Jacobian with respect to $(\tau,\chi)$ is $ms$ at $\chi=0$. On each smooth portion of the worldsheet where $s\neq0$, it allows tangential displacements to be absorbed into a local reparametrisation, leaving $\chi$ as the independent normal displacement. Note that fixed $\tau$ is not fixed target time. Let us define
\begin{equation}
p=ms-\kappa c\chi/s,\qquad q=m\sin(\theta_{\rm cl}+\kappa\chi/(ms)).
\end{equation}
With $e_\tau=\partial_\tau X$ on the background, \eqref{bg} and the constraint give $\partial_\tau N=-(\kappa c/(ms^2))e_\tau$. The induced metric of the perturbed worldsheet is consequently $\gamma_{\tau\tau}=-p^2+\dot\chi^2$, $\gamma_{\sigma\sigma}=q^2+\chi'^2$, $\gamma_{\tau\sigma}=\dot\chi\chi'$. The exact Nambu-Goto density and its momentum are
\begin{align}
 \mathcal L_{\rm NG}&=-T\sqrt{p^2(q^2+\chi'^2)-q^2\dot\chi^2},\\
 P_\chi&=\frac{Tq^2\dot\chi}{\sqrt{p^2(q^2+\chi'^2)-q^2\dot\chi^2}}.
\end{align}
Solving for the velocity and forming $P_\chi\dot\chi-\mathcal L_{\rm NG}$ gives, on the local positive-$p,q$ branch,
\begin{equation}
 \mathcal H_{\rm NG}=p\sqrt{q^2+\chi'^2}\sqrt{T^2+P_\chi^2/q^2}.
 \label{exactH}
\end{equation}
This exact expression is convenient because it includes the change of the canonical momentum induced by derivative interactions.

Put $g=T^{-1/2}$, $\chi=g\varphi$, $P_\chi=\pi/g$. Expanding \(p,q\) in \(\chi\) and collecting powers of \(g\) in \eqref{exactH} gives \(H=H_{\rm bg}+H_2+gH_3+g^2H_4+\cdots\), where the term linear in $\varphi$ cancels identically, as it must about a solution. Here \(H_{\rm bg}=2\pi Tm^2s^2\), \(H_j=\int d\sigma\,\mathcal H_j\), and
\begin{align}
 \mathcal H_2&=\tfrac12(\pi^2+\varphi'^2-M^2\varphi^2),\\
 \mathcal H_3&=a\left[\tfrac{\kappa^2}{3}\varphi^3-\varphi(\pi^2+\varphi'^2)\right],\\
 \mathcal H_4&=\alpha\varphi^4+\beta\varphi^2(\pi^2+\varphi'^2)
 -\gamma_4(\pi^2-\varphi'^2)^2,
 \label{H4}\\
 a&=\frac{\kappa c}{ms^2},~ \alpha=\frac{\kappa^4(4-3s^2)}{24m^2s^4},~
 \beta=\frac{\kappa^2(s^2+4c^2)}{4m^2s^4},~ \gamma_4=\frac{1}{8m^2s^2}.\notag
\end{align}
The equal coefficients of the momentum and gradient terms in \(\mathcal H_4\) follow from the cubic Lagrangian: it contains \(a\varphi\dot\varphi^2\), so \(\pi=\dot\varphi+2ga\varphi\dot\varphi+O(g^2)\), and the Legendre transform adds \(2a^2\varphi^2\pi^2\) to \(-\mathcal L_4|_{\dot\varphi=\pi}\).

\section{Quantum response at leading inverse tension}
We work at finite Fourier cutoff $|n|\le L$ and Weyl-order the projected Hamiltonian polynomials in the \(2L+1\) oscillator pairs, subtleties of both we would discuss. The cutoff regulates the short-wavelength contributions to the interaction corrections and lets us examine the ultraviolet behaviour mode by mode. At $\tau_0$ we prepare the pure state
\begin{equation}
 \Psi_0(Q)=\prod_j(\Omega_j/\pi)^{1/4}e^{-\Omega_j Q_j^2/2},
 \quad \Omega_j=\sqrt{n_j^2+\mu^2},\quad\mu>0.
 \label{state}
\end{equation}
The covariance $\Sigma$ of $z=(Q_j,P_j)_j$ has diagonal entries $1/(2\Omega_j),\Omega_j/2$. This preparation is the vacuum of an auxiliary massive free field of mass $\mu$ on the spatial circle\footnote{Remember, instantaneous quadratic Hamiltonian contains modes with $\omega_n^2(\tau)<0$, which possess no normalisable ground state. We therefore prepare a pure Gaussian state using positive auxiliary frequencies $\Omega_n=\sqrt{n^2+\mu^2}$.}. The results below depend on this choice of state.
At finite cutoff, the canonical relations  $[\varphi_L(\sigma),\pi_L(\sigma)]=\ii d_L$ with $d_L=(2L+1)/(2\pi)$ being regulated version of the coincident-point delta function. For example, the two Hermitian prescriptions for the local product with two fields and two momenta satisfy
\begin{equation}
 \hat\pi\hat\varphi^2\hat\pi-
 \operatorname{Weyl}(\varphi^2\pi^2)=\frac{d_L^2}{2}\,\mathbf 1.
\end{equation}
This follows by commuting the two momenta to the right, and the Weyl product is $\hat\varphi^2\hat\pi^2-2\ii d_L\hat\varphi\hat\pi-d_L^2/2$. The unsymmetrised product $\hat\varphi^2\hat\pi^2$ is not Hermitian. Its Hermitian part obeys
\begin{align}
 \tfrac12(\hat\varphi^2\hat\pi^2+\hat\pi^2\hat\varphi^2)
 &=\operatorname{Weyl}(\varphi^2\pi^2)-\tfrac12d_L^2\mathbf 1.
\end{align}
The difference is therefore an additive term in the Hamiltonian which, although cutoff dependent, does not affect the Heisenberg evolution or the OTOC. This observation does not, however, establish a unique quantisation prescription for the full string theory. Weyl ordering is part of the definition of the regulated model considered here.

\subsection{Perturbative expansion on the folded time contour}
\begin{figure}[!t]
 \centering\includegraphics[width=\columnwidth]{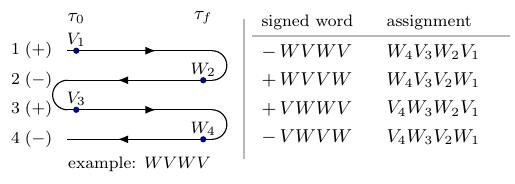}
 \caption{The folded time contour, with one example of the insertions (left) and the four signed words (right). The operator order reads from branch 4 to branch 1.}
 \label{skcompact}
\end{figure}

The alternating word $WVWV$ requires a four-fold Schwinger--Keldysh contour, with two forward and two backward legs, signs $\eta=(+,-,+,-)$ and the same initial density matrix on the trace \cite{Schwinger1961,Keldysh1965,HaehlSK,HaehlClassification,HoravaMogni2020}. Figure~\ref{skcompact} shows the four signed words and their contour assignments.
The corresponding interaction-picture contour exponential
\begin{equation}
\mathcal T_C\exp[-\ii\sum_{b=1}^4\eta_b\int_{\tau_0}^{\tau_f}(gH_{3,I}^{(b)}+g^2H_{4,I}^{(b)})d\tau]
\end{equation}
gives one quartic or two cubic insertions at order $g^2$. We evaluate the signed combination by the equivalent canonical expansion of $W=U_I^\dagger W_0U_I$, where $I$ denotes free interaction-picture evolution. With $W_0=Q_{m,c,I}(\tau_f)$\footnote{We denote by $W_{k,j_1j_2\cdots}$ the contribution to $W$ at order $g^k$ generated by insertions of $H_{j_1},H_{j_2},\dots$, with $k=\sum_i(j_i-2)$.} and dummy worldsheet times $t,t'$,
\begin{align}
 W&=W_0+gW_1+g^2(W_{2,4}+W_{2,33})+\cdots,\\
 W_1&=\ii\int_{\tau_0}^{\tau_f}dt\,[H_{3,I}(t),W_0],\\
 W_{2,4}&=\ii\int_{\tau_0}^{\tau_f}dt\,[H_{4,I}(t),W_0],\\
 W_{2,33}&=-\int_{\tau_0}^{\tau_f}dt\int_{\tau_0}^t dt'\,
 [H_{3,I}(t'),[H_{3,I}(t),W_0]].
\end{align}
Since $V=P_{m,c}(\tau_0)$ is defined at the preparation time, only $W=Q_{m,c}(\tau_f)$ undergoes interaction-dependent evolution.

\begin{figure}[!t]
 \centering\includegraphics[width=.98\columnwidth]{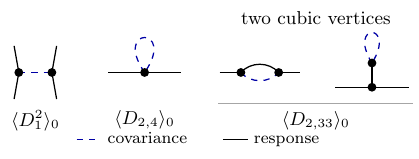}
 \caption{Contractions in \eqref{master}: cubic variance, quartic self-contraction and two double-cubic response topologies.}
 \label{intcompact}
\end{figure}

Let us now define the commutator $D_j=[W_j,V]/\ii$. Then $D_0=A_m(\tau_f,\tau_0)$ is a number, $D_1$ is linear in the initial operators, and both second-order responses are quadratic in them. Since $\langle D_1\rangle_0=0$, the OTOC is
\begin{align}
 C_{m,L}={}&D_0^2+\frac1T\left[\langle D_1^2\rangle_0
 +2D_0\langle D_{2,4}\rangle_0\right.\notag\\
 &\left.\hspace{24mm}+2D_0\langle D_{2,33}\rangle_0\right]+O(T^{-2}).
 \label{master}
\end{align}
The remainder is understood as a formal expansion at fixed $L$, which contains only even powers of $g$ by the parity $z\to-z$, $g\to-g$ and the centred state. The first correction in \eqref{master} is the variance of the one-cubic response, while the other two change the mean response (Fig.~\ref{intcompact}).

\subsection{Application of the truncated Wigner approximation}
\label{sec:classicalequiv}
The relation between a quantum OTOC and a Wigner-weighted average of the squared classical Poisson bracket is a general result of the Wigner--Weyl formalism \cite{Polkovnikov2010,MichelUrbinaSchlagheck2024,GrossmannBeims2025,Nakata2026}. In the following we apply it to the normal field of the pulsating string. In our variables the expansion is in $g=T^{-1/2}$, and at fixed Fourier cutoff the polynomial vertices make the equality through $g^2=T^{-1}$ particularly transparent. The equality itself is independent of the target geometry and of integrability. The string enters through the Hamiltonian, the mode functions and the interpretation of the initial data.


Let $z=(Q_j,P_j)_j$ denote the initial canonical variables, with
the Poisson bracket defined by
$\{f,h\}_{\PB}=\partial_a f J_{ab}\partial_b h$, where $J$ is
the direct sum of the blocks
$\left(\begin{smallmatrix}0&1\\-1&0\end{smallmatrix}\right)$.
If two operators have Weyl symbols $f$ and $h$, the symbol of
their product is given by \cite{Hillery1984,Polkovnikov2010}
\begin{align}
 f\star h&=f\exp(\ii\Lambda/2)h,\qquad
 \Lambda=\overleftarrow\partial_a J_{ab}
                  \overrightarrow\partial_b,\\
 \frac{f\star h-h\star f}{\ii}
 &=\{f,h\}_{\PB}-\frac{1}{24}f\Lambda^3h+\cdots .
 \label{moyalExpansion}
\end{align}
The first term on the right is the classical Poisson bracket,
while the remaining terms distinguish the quantum commutator from
its classical counterpart. Note, however, that the first
correction requires three derivatives of each function. If either
function is linear or quadratic in $z$, all such corrections vanish.

This is precisely the situation here. Let \(w_j\), \(v_0\) and \(h_j(t)\) be the Weyl symbols of \(W_j\), \(V\) and \(H_{j,I}(t)\). Since the free evolution is linear, \(w_0\) and \(v_0\) are linear in the initial variables, while \(h_3\) and \(h_4\) are cubic and quartic. The bracket of the cubic \(h_3\) with the linear \(w_0\) is quadratic, that of the quartic \(h_4\) with \(w_0\) is cubic, and in the double-cubic term the first bracket is quadratic and the second gives a cubic. At every step one factor has degree at most two, so the quantum bracket in \eqref{moyalExpansion} reduces exactly to the Poisson bracket.

It remains to compute the symbol of $D^2$, whose expectation value
gives the OTOC. In general, the symbol of a square is not the square
of the symbol. Writing $d_2=d_{2,4}+d_{2,33}$, we obtain
\begin{align}
 d\star d={}&D_0^2+2gD_0d_1+g^2(d_1\star d_1+2D_0d_2)+O(g^3).
\end{align}
Since $d_1$ is linear, we may write $d_1=\ell^{\mathsf T}z$.
The only possible correction to its ordinary square is
$(\ii/2)\ell^{\mathsf T}J\ell$, which vanishes because $J$ is
antisymmetric, and all higher derivatives of $d_1$ vanish. Hence
$d_1\star d_1=d_1^2$, and the symbol of $D^2$ becomes
\begin{align}
 (D^2)_{\mathrm W}={}&D_0^2+2gD_0d_1
 +g^2(d_1^2+2D_0d_2)+O(g^3).
\end{align}

In the Wigner representation, the expectation value of an operator with Weyl symbol \(f(z)\) is exactly
\begin{equation}
 \langle F\rangle_0=\int dz\,\mathcal W_0(z)f(z).
\end{equation}
For the initial state \eqref{state}, the Wigner function is
\begin{equation}
 \mathcal W_0(z)=
 \prod_j\pi^{-1}
 e^{-\Omega_jQ_j^2-P_j^2/\Omega_j}.
 \label{wignerDensity}
\end{equation}
This function is positive and may therefore be viewed as a probability distribution over initial normal-field profiles and canonical momenta. Each sample specifies $\chi(\tau_0,\sigma)=g\sum_j Q_j f_j(\sigma)$ and $P_\chi(\tau_0,\sigma)=g^{-1}\sum_jP_j f_j(\sigma)$, with $[\hat Q_j,\hat P_l]=i\delta_{jl}$, hence a nearby initial string in the local normal gauge and its initial motion. The Wigner distribution describes an ensemble of initially perturbed strings centred on the circular solution. The Fourier amplitudes and their conjugate momenta specify different initial shapes, orientations and departures from the background pulsation. In the quadratic theory, all these configurations have the same response to an additional perturbation. Interactions, however, make the response depend on the initial configuration. The OTOC then measures the average of their squared responses, weighted by the Wigner distribution of the chosen quantum state. This interpretation holds within our perturbative expansion at finite Fourier cutoff.

Averaging $(D^2)_{\mathrm W}$ over this distribution, we find
\begin{align}
 C_{m,L}={}&D_0^2+g^2\int dz\,\mathcal W_0(z)
 [d_1^2+2D_0d_2]+O(g^4).
 \label{wignerCoefficients}
\end{align}
The term linear in $g$ vanishes because $d_1$ is linear in the
initial variables and the Gaussian is centred. More generally,
the odd powers vanish by the simultaneous parity
$z\to-z$, $g\to-g$. Note that \eqref{wignerCoefficients} is still
a quantum expectation value, no classical approximation has been
made in obtaining it.

To understand this classically, fix an initial condition \(z\) and solve the classical Hamilton equations with the same Fourier cutoff and interaction Hamiltonian. Let \(Q^{\rm cl}_{m,c}(\tau_f;z)\) be the final coordinate. Varying the initial value while holding all other initial variables fixed gives the classical response
\begin{align}
 R(z)=\frac{\partial Q^{\rm cl}_{m,c}(\tau_f;z)}
             {\partial Q_{m,c}(\tau_0)}
 =\{Q^{\rm cl}_{m,c}(\tau_f;z),
                 P_{m,c}(\tau_0)\}_{\PB}.
\end{align}

To relate this response to the quantum calculation,
we expand the classical trajectory in powers of $g$. In the
interaction picture, classical evolution of functions is generated
by
$\partial_t\mathcal U=\mathcal U(g\mathcal R_3+
g^2\mathcal R_4+\cdots)$, with $\mathcal R_jf=\{f,h_j(t)\}_{\PB}$ and $\mathcal U(\tau_0)=1$.
Consequently,
\begin{equation}
 Q^{\rm cl}_{m,c}
 =w_0+gw_1+g^2(w_{2,4}+w_{2,33})+O(g^3).
\end{equation}
Taking the Poisson bracket with the initial momentum, we obtain
\begin{equation}
 R(z)=D_0+gd_1(z)+g^2d_2(z)+O(g^3).
\end{equation}
The functions $d_j$ obtained earlier from the quantum commutators
are therefore precisely the successive corrections to the
classical response.

Squaring this response gives
\begin{align}
 R(z)^2={}&D_0^2+2gD_0d_1
 +g^2(d_1^2+2D_0d_2)+O(g^3),
\end{align}
which is identical, through order $g^2$, to the Weyl symbol of
the quantum square calculated above. Averaging both expressions
over the same initial distribution, we arrive at
\begin{align}
 C_{m,L}(\tau_f,\tau_0)={}&
 \int dz\,\mathcal W_0(z)
 \left[
 \frac{\partial Q^{\rm cl}_{m,c}(\tau_f;z)}
      {\partial Q_{m,c}(\tau_0)}
 \right]^2\bigg|_{g^0,g^2}
 +O(T^{-2}),
 \label{wigner}
\end{align}
where we retain the contributions through order $g^2$ after
averaging.
Through the leading interaction order, the quantum OTOC is thus an average of the squared sensitivities of the initially deformed strings, not the sensitivity of an averaged string.

The identity
\begin{equation}
 \langle R^2\rangle_{\mathcal W_0}
 =\langle R\rangle_{\mathcal W_0}^2
 +\operatorname{Var}_{\mathcal W_0}(R),
\end{equation}
separates the squared mean response from the variance. Expanding each term gives
\begin{align}
 \langle R\rangle_{\mathcal W_0}
 &=D_0+g^2\langle d_2\rangle_{\mathcal W_0}
   +O(g^4),\\
 \operatorname{Var}_{\mathcal W_0}(R)
 &=g^2\langle d_1^2\rangle_{\mathcal W_0}
   +O(g^4).
\end{align}
The three interaction contributions in \eqref{master} thus acquire a
classical meaning. The first measures the spread in the response
among different initial configurations, while the quartic and
double-cubic contributions shift the mean response away from its
free value.

For the Gaussian distribution \eqref{wignerDensity}, these
averages are particularly simple. Writing $d_1=\ell^{\mathsf T}z$
and $d_{2,j}=z^{\mathsf T}\mathcal K_jz$, we have
\begin{equation}
 \langle D_1^2\rangle_0=\ell^{\mathsf T}\Sigma\ell,\qquad
 \langle D_{2,j}\rangle_0=\operatorname{tr}(\mathcal K_j\Sigma).
 \label{gaussianCoeff}
\end{equation}
At maximal radius, an initial displacement in the winding-matched mode of the circular background generates an infinitesimal rigid rotation. In the interacting theory, the response to the same mode displacement depends on the initial fluctuations in other harmonics. Thus, different initially deformed strings need not respond identically to the same perturbation.

The positive Gaussian Wigner function permits the ensemble interpretation, but the equality through $T^{-1}$ follows from the Wigner-Weyl algebra at fixed cutoff with the specified Hamiltonian.\footnote{At order $g^3$, the Moyal correction to a bracket between two cubic polynomials is a constant and is removed by the final commutator with $V$. At order $g^4=T^{-2}$, products such as $d_2\star d_2$ can differ from their ordinary counterparts; these terms alone do not determine the full difference at that order.} This is an application of the standard leading-order truncated Wigner approximation \cite{Polkovnikov2010}: in the unrescaled variables $(\chi,P_\chi/T)$ the classical Hamiltonian flow is independent of $T$ and the canonical commutator is $\ii/T$, so $1/T$ plays the role of the effective Planck constant.

\section{Response of the ensemble: a worked example}

Let us now illustrate how the three interaction terms in \eqref{master}
are calculated. We choose $m=3$, $k=0.8$, $T=100$ and $\mu=1$.
The initial state is prepared at the point of maximum string radius,
$\tau_0=K(0.8)/3=0.66510093$, and the OTOC is evaluated at
$\tau_f=0.92$, before the string collapses again. The exact free
response is $D_0=1.13136189$, giving the free OTOC $D_0^2=1.27997972$.
We first retain harmonics up to $L=6$, giving thirteen independent
real oscillators.

Consider the contribution $\langle D_1^2\rangle_0$ from the cubic
interaction. Since both external operators belong to the cosine mode
$n=m$, the spatial integrals greatly simplify the calculation. In
particular,
\begin{equation}
 \int f_{m,c}^2f_0\,d\sigma=\frac{1}{\sqrt{2\pi}},
 \qquad
 \int f_{m,c}^2f_{2m,c}\,d\sigma=\frac{1}{2\sqrt{\pi}}.
\end{equation}
Since $w_0$ and $v_0$ involve only the $(m,c)$ mode, the two brackets replace two of the three fields in $\mathcal H_3$ by $f_{m,c}$ or $f_{m,c}'$, and the products $f_{m,c}^2$, $f_{m,c}'^2$ and $f_{m,c}f_{m,c}'$ contain only the harmonics $0$ and $2m$, so that orthogonality leaves only $f_0$ and $f_{2m,c}$ (the latter through $f_{2m,c}'$ in the last product). Thus,
although we have thirteen oscillators, only the $n=0$ and $n=6$
sectors enter the first-order response, the former includes the
time-translation solution discussed earlier.
The polynomial $d_1$ therefore takes the form
\begin{equation}
 d_1=\ell_{0Q}Q_0+\ell_{0P}P_0
     +\ell_{6Q}Q_{6,c}+\ell_{6P}P_{6,c},
\end{equation}
where the coefficients $\ell$ are obtained by integrating the cubic
interaction using the free mode functions. The initial Gaussian
state has widths $\Omega_0=1$ and $\Omega_6=\sqrt{37}$. Averaging
$d_1^2$ over this state gives
\begin{equation}
 \langle D_1^2\rangle_0
 =\frac{\ell_{0Q}^2+\ell_{0P}^2}{2}
 +\frac{\ell_{6Q}^2}{2\sqrt{37}}
 +\frac{\sqrt{37}\ell_{6P}^2}{2}.
\end{equation}
Evaluating the coefficients, we obtain
$\langle D_1^2\rangle_0=0.157440$. Since only the $n=0$ and $n=6$
sectors contribute, this number remains unchanged when further
harmonics are included.

The quartic interaction is different, since it depends on the
fluctuations of the entire retained field. To calculate it, we first
need the coordinate and momentum variances at an intermediate time
$t$. With the free evolution matrix
\begin{equation}
 S_n(t)=
 \begin{pmatrix}
 A_n&B_n\\
 \dot A_n&\dot B_n
 \end{pmatrix},
\end{equation}
the initial Gaussian covariance evolves into
\begin{equation}
 \frac12 S_n
 \begin{pmatrix}
 1/\Omega_n&0\\
 0&\Omega_n
 \end{pmatrix}
 S_n^{\mathsf T}
 =
 \begin{pmatrix}
 q_n&u_n\\
 u_n&p_n
 \end{pmatrix}.
\end{equation}
Here $q_n$ and $p_n$ are the coordinate and momentum variances,
while $u_n$ describes their correlation. Summing over the retained
harmonics gives
\begin{align}
 X_L&=\frac{q_0+2\sum_{n=1}^L q_n}{2\pi},&
 Y_L&=\frac{p_0+2\sum_{n=1}^L p_n}{2\pi},\\
 Z_L&=\frac{\sum_{n=1}^L n^2q_n}{\pi},&
 U_L&=\frac{u_0+2\sum_{n=1}^L u_n}{2\pi}.
\end{align}
These are, respectively, the expectation values of $\varphi^2$,
$\pi^2$, $\varphi'^2$ and $(\varphi\pi+\pi\varphi)/2$ at a point
on the string. They are independent of the spatial position because
the sine and cosine modes have identical initial widths.

We must next determine how the quartic interaction at time $t$
affects the response between $\tau_0$ and $\tau_f$. The relevant
coefficients, obtained from the Poisson brackets with the two
external operators, are
\begin{align}
 \xi_Q&=A_fB_m-B_fA_m,&
 \xi_P&=A_f\dot B_m-B_f\dot A_m,\\
 \zeta_Q&=A_m,& \zeta_P&=\dot A_m,
\end{align}
where $A_f=A_m(\tau_f)$ and $B_f=B_m(\tau_f)$, while the remaining
functions are evaluated at $t$.

Taking two derivatives of the quartic Hamiltonian \eqref{H4}
and averaging over the Gaussian state gives
\begin{align}
 \mathcal K_{QQ}&=12\alpha X_L
       +2\beta(Y_L+Z_L+m^2X_L)\notag\\
       &\quad+4\gamma_4m^2Y_L-12\gamma_4m^2Z_L,\\
 \mathcal K_{PP}&=2\beta X_L-12\gamma_4Y_L+4\gamma_4Z_L,~~
 \mathcal K_{QP}=4\beta U_L.
\end{align}
For instance, differentiating the term $\alpha\varphi^4$ twice
leaves $12\alpha\varphi^2$, whose expectation value is
$12\alpha X_L$, while the factors of $m^2$ arise from spatial
derivatives of the external mode functions. Arranging these
expressions into a symmetric matrix $\mathcal K$, the quartic
contribution becomes
\begin{equation}
 \langle D_{2,4}\rangle_0
 =\int_{\tau_0}^{\tau_f}dt\,\xi^{\mathsf T}\mathcal K\zeta.
 \label{quarticint}
\end{equation}
For $L=6$, this integral gives $0.375318$.

Finally, the two cubic vertices contribute to the mean response through the two contractions shown in Fig.~\ref{intcompact}. Using the nested commutator for $W_{2,33}$, we take the bracket with the initial momentum, contract the two remaining initial variables with $\Sigma$, and integrate over $\tau_0\leq t'\leq t\leq\tau_f$. At $L=6$ this gives $\Delta_{33}=\langle D_{2,33}\rangle_0=-0.186987$. Unlike the first-order response variance, this contribution samples the whole retained spectrum.

We can now combine the three contributions using \eqref{master}:
\begin{align}
 \delta C_{m,6}
 &=\frac{0.157440+2D_0(0.375318-0.186987)}{100}
 \notag\\
 &\simeq 0.005836,\qquad C_{m,6}\simeq 1.285816.
\end{align}
The free response is only modestly amplified in this example, and at $L=6$ the leading interaction correction is less than one percent of the free value. Neither observation bounds the higher-order corrections. Repeating the calculation with more
harmonics gives the results in Table~\ref{tab}. Note that the
first contribution remains fixed, whereas the other two change
considerably and eventually reverse the sign of the correction.


\begin{table*}[t]
 \centering\small
 \caption{Leading interaction contributions for the chosen Gaussian state. Here $V_1=\langle D_1^2\rangle_0$, $\Delta_4=\langle D_{2,4}\rangle_0$, $\Delta_{33}=\langle D_{2,33}\rangle_0$. We include the total OTOC through order $1/T$ and the relative correction in percent.}
 \label{tab}
 \begin{tabular}{rrrrrrr}\toprule
 $L$ & $V_1$ & $\Delta_4$ & $\Delta_{33}$ & $\delta C_{m,L}$ & $C_{m,L}$ & $100\,\delta C_{m,L}/D_0^2$\\\midrule
 6&0.157440&0.375318&-0.186987&+0.005836&1.285816&+0.456\\
 12&0.157440&-0.400224&-1.411413&-0.039418&1.240562&-3.080\\
 24&0.157440&-3.719742&-5.545853&-0.208080&1.071899&-16.257\\
 \bottomrule
 \end{tabular}
\end{table*}

The results in Table~\ref{tab} have two rather different origins. The cubic-response variance is exactly independent of the cutoff once $L\geq 2m$, at this perturbative order and for our choice of external modes. This is a spatial selection rule, and is not a statement that the variance is independent of the initial quantum state. The mean shift, on the other hand, samples all the retained modes. Short waves have small coordinate variance but large momentum and gradient variances. In two dimensions these latter local contractions grow as $L^2$, while the field variance grows logarithmically. The derivative terms in the vertices are therefore particularly sensitive to short wavelengths. For the chosen parameters, the leading quartic term is $-0.00760116 L^2$; the double-cubic term is also large and negative in the range calculated. The numerical variation of the double-cubic contribution is consistent with quadratic growth in this range, but is not a derivation of its asymptotic divergence. At $L=24$ the magnitude of the total correction is already about $16\%$ of the free result.

The mean shift is thus a property of the regulated model, not a continuum prediction. A continuum calculation would have to renormalise the time-dependent quadratic terms induced by the quartic contractions, determine the ultraviolet structure of the two-cubic contributions, and account for the observable, state and quantisation prescription. Normal ordering may remove some local contractions but does not by itself settle the two-vertex problem. We leave this programme outside the present calculation, and instead examine how the finite-cutoff results depend on the preparation.

\subsection{Dependence on the initial state and preparation time}
\begin{figure}[t]
 \centering\includegraphics[width=.98\columnwidth]{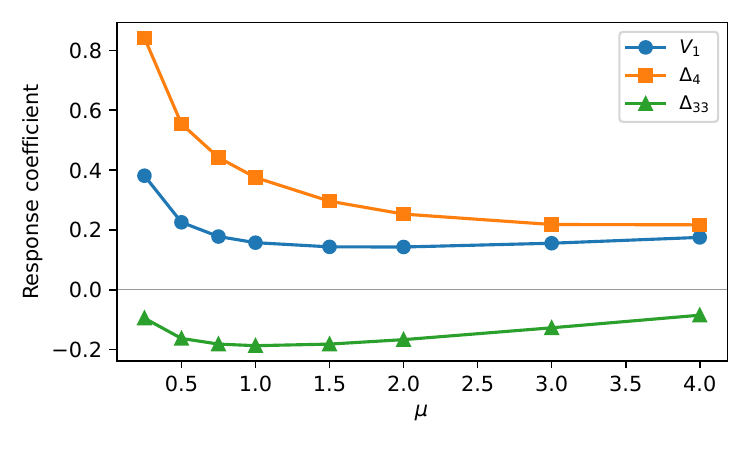}
 \caption{The cubic variance $V_1$ and mean shifts $\Delta_4$, $\Delta_{33}$ as functions of the auxiliary mass $\mu$, at $L=6$ and with the other parameters of Table~\ref{tab}. Points are computed values; the lines guide the eye.}
 \label{stateplot}
\end{figure}

The auxiliary frequency $\Omega_n=\sqrt{n^2+\mu^2}$ specifies the initial fluctuations rather than the dynamics. We vary $\mu$ at fixed $m=3$, $k=0.8$, $L=6$, $T=100$, $\tau_0=K/m$ and $\tau_f=0.92$. Figure~\ref{stateplot} gives the three response coefficients. The sensitivity of the cubic variance at small $\mu$ arises in part from the zero-mode coordinate variance $1/(2\mu)$. Thus, although the leading response variance is independent of the cutoff for $L\geq 2m$, it depends on the initial state. There is no preferred value of $\mu$ selected by the instantaneous inverted quadratic Hamiltonian.

We also prepare the same Gaussian in the canonical normal variables at different initial times, keeping the duration $\tau_f-\tau_0=0.25489907$ and $\mu=1$ fixed. These are different preparations on the same background, not time translations of an evolved quantum state. Table~\ref{timeprep} shows that the total correction changes sign even at fixed cutoff when the preparation time is changed. At a generic initial time the canonical initial conditions of $A_m$ no longer select a pure rotation: the derivative of $1/\sn u$ at $u_0$ is nonzero. The selected response then also contains the second Lam\'e solution. The values of the interacting coefficients should thus be read together with their preparation and the specified observable. The numerical results are obtained by integrating the free transfer matrices and the corresponding interaction kernels, with convergence checked under refinement of the time grid.

\begin{table}[t]
 \centering\small
 \caption{Dependence on preparation time at $L=6$, $\mu=1$, $T=100$, with fixed duration $0.25489907$.}
 \label{timeprep}
 \begin{tabular}{rrrrr}\toprule
 $\tau_0$&$V_1$&$\Delta_4$&$\Delta_{33}$&$\delta C$\\\midrule
0.50000&0.10758&0.05864&-0.17692&-0.00159\\
0.55000&0.10413&0.10693&-0.17423&-0.00046\\
0.66510&0.15744&0.37532&-0.18699&+0.00584\\
0.75000&0.36690&1.15464&-0.14417&+0.02769\\
 \bottomrule\end{tabular}
\end{table}
\Needspace{4\baselineskip}\subsection{Range of perturbative validity}

The inverse-tension expansion is not uniform as the worldsheet approaches collapse. We can estimate its range directly from the exact Hamiltonian \eqref{exactH}. In terms of the canonical field, its factors are
\begin{align}
 p&=ms(1-ga\varphi),\qquad b=\frac{\kappa g\varphi}{ms},\notag\\
 q&=ms\cos b+mc\sin b,\notag\\
 \mathcal H_{\rm NG}&=T p q
 \sqrt{1+\frac{g^2\varphi'^2}{q^2}}
 \sqrt{1+\frac{g^2\pi^2}{q^2}}.
\end{align}
The normal-coordinate expansion requires $|ga\varphi|\ll1$ and $|b|\ll1$ and the square roots require $|g\varphi^{\prime}/q|\ll1$ and $|g\pi/q|\ll1$. Taking the mean squares of these four dimensionless quantities in the free Gaussian ensemble, with $q=ms$ at leading order, gives the diagnostics
\begin{align}
 \epsilon_a&=\frac{a^2X_L}{T}, & \epsilon_b&=\frac{\kappa^2 X_L}{Tm^2s^2},\\
 \epsilon_\sigma&=\frac{Z_L}{Tm^2s^2}, & \epsilon_\pi&=\frac{Y_L}{Tm^2s^2}.
 \label{diagnostics}
\end{align}
All four are dimensionless and should be small throughout the chosen interval, not just at its beginning. They estimate typical field sizes at a point, and they do not give a uniform bound on the Gaussian ensemble, whose support is unbounded. Nor do they bound secular enhancements of the response at higher orders. The relative size of the computed $1/T$ correction, preferably also its individual terms before cancellations, provides a separate diagnostic.

In particular, the derivative terms contain the factor $1/(Ts^2)$ but the variances and the other vertices themselves also depend on time. Close to collapse $s\sim\kappa(\tau_c-\tau)$, and the two local normal solutions behave as $s^{-1}$ and $s^2$. For a Gaussian with nonzero variance in the singular branch, the free field variance is of order $s^{-2}$ and the momentum variance of order $s^{-4}$. Since $a\sim s^{-2}$, $\epsilon_a$ and $\epsilon_\pi$ can then grow as $1/(Ts^6)$ at fixed cutoff. This formal estimate explains why taking $T$ large does not justify evolution arbitrarily close to collapse.

\begin{figure}[t]
 \centering\includegraphics[width=.98\columnwidth]{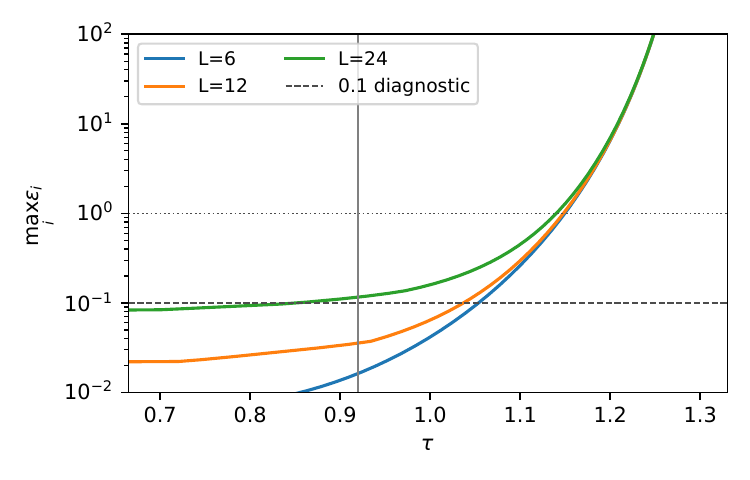}
 \caption{The largest squared fluctuation-size diagnostic $\epsilon_*(\tau)$ for $T=100$, with the other parameters of Table~\ref{tab}. The horizontal lines indicate $0.1$ and unity, and the vertical line marks $\tau_f=0.92$.}
 \label{validplot}
\end{figure}

For the parameters of Table~\ref{tab}, define $\epsilon_*(\tau)=\max(\epsilon_a,\epsilon_b,\epsilon_\sigma,\epsilon_\pi)$. Table~\ref{validtable} gives the first time $\tau_{0.1}$ at which it reaches $0.1$ for two tensions. This threshold is illustrative, not a sharp validity bound. At $T=100$, the $L=6,12$ examples remain below $0.1$, whereas the $L=24$ example exceeds it and illustrates cutoff sensitivity rather than a controlled prediction. Both the auxiliary-mass and preparation-time scans remain below $0.03$. Increasing the tension extends the estimated range of validity, but the expansion remains non-uniform near collapse (Fig.~\ref{validplot}). At fixed tension, large cutoffs also spoil the expansion. The results therefore concern finite times and finite cutoffs.

\begin{table}[t]
 \centering\small
 \caption{First crossing of $\epsilon_*=0.1$ for the state and preparation of Table~\ref{tab}, estimated from the free covariance.}
 \label{validtable}
 \begin{tabular}{rrr}\toprule
 &\multicolumn{2}{c}{$\tau_{0.1}$}\\[-2pt]
 $L$&$T=100$&$T=400$\\\midrule
6&1.0536&1.1171\\
12&1.0368&1.1133\\
24&0.8508&1.0923\\
 \bottomrule\end{tabular}
\end{table}

\Needspace{4\baselineskip}\section{Conclusion}
We have studied how a normal fluctuation on the pulsating string in $\mathbb R\times S^2$ responds to a change in its initial data. At quadratic order the winding-matched $QP$ OTOC for preparation at maximal radius is the squared radius ratio $r^2(\tau_0)/r^2(\tau)$. It measures the normal projection of a rigid rotation; the polar response at fixed target time remains constant. The formal Lam\'e bands also distinguish instantaneous amplification from periodic instability. Neither implies chaos in the integrable model, and physical continuation through collapse is not established here.

Interactions turn this response into a distribution over initially deformed strings. Applying the general truncated Wigner approximation, we obtain the OTOC through leading inverse-tension order by averaging the squared classical sensitivities with the initial Wigner weights. For our chosen observable, the spread in response involves only the zero and twice-winding harmonics, while the shift in its mean samples the entire retained spectrum. The dependence on the Gaussian preparation and the quantitative fluctuation-size estimates delimit the interpretation of these results. In particular the mean shift is ultraviolet sensitive, and the expansion deteriorates as the string shrinks. The interacting calculation concerns a Weyl-ordered, finite-cutoff single-normal-field bosonic toy model on a smooth worldsheet interval, not a renormalised continuum observable or the full superstring correction.

\section*{Acknowledgements}
ABan was supported in part by an OPERA grant and a seed grant NFSG/PIL/2023/P3816 from BITS- Pilani, and further an early career research grant ANRF/ECRG/2024/002604/PMS from ANRF India. He also acknowledges financial support from the Asia Pacific Center for Theoretical Physics (APCTP) via an Associate Fellowship.

\section*{Declaration of competing interest}

No conflict of interest.

\section*{Declaration of generative AI and AI-assisted technologies in the manuscript preparation process}
During the preparation of this work, ChatGPT (OpenAI) was used to assist heavily with the numerical code and preparation of diagrams. Calculations and presentation are the Author's. The Author takes responsibility of the ideas presented. 

\begingroup\small\setlength{\bibsep}{2pt}
\bibliographystyle{elsarticle-num}
\bibliography{pulsating_OTOC_PLB_submission_references}
\endgroup
\end{document}